\documentclass[11pt]{article}
\usepackage{geometry}
\usepackage{amsmath, amssymb, amsthm}
\usepackage{graphicx}
\usepackage{bm}
\usepackage[linesnumbered,ruled]{algorithm2e}
\usepackage{fullpage}
\usepackage{mathtools}
\usepackage{url}
\usepackage{color} 
\usepackage{booktabs}
\newtheorem{theorem}{Theorem}[section]
\newtheorem{lemma}{Lemma}[section]

\newtheorem{claim}{Claim}[section]

\title{A Fully Combinatorial Submodular Function 
Minimization Algorithm with Priority Updates}
\author{Naoyuki Kamiyama\thanks{This work was 
supported by JSPS KAKENHI Grant Number JP24K14825.}
}
\date{Graduate School of Informatics\\ 
Kyoto University \\ 
Kyoto, Japan \\
\url{kamiyama@amp.i.kyoto-u.ac.jp}}

\begin{document}

\maketitle

\begin{abstract}
In this paper, we consider the problem of 
minimizing a submodular function. 
In particular, we focus on a fully combinatorial algorithm, 
which needs 
only addition, subtraction and comparison in addition to 
oracle access. 
We propose 
a new fully combinatorial algorithm 
for submodular function minimization. 
The proposed algorithm improves the time complexity of 
the fastest known fully combinatorial algorithm
for submodular function minimization. 
Furthermore, the proposed algorithm avoids explicitly 
maintaining a base of the associated base polyhedron 
as a convex combination of extreme bases.
\end{abstract}

\section{Introduction} 

A submodular function, which is a discrete analogue of a convex function, 
plays an important role in combinatorial optimization.
A fundamental problem 
is to find a minimizer of a given submodular function,
and this problem can be solved in polynomial time 
(see, e.g., \cite{GrotschelLS93,IwataFF01,Schrijver00}). 
The time complexity of the 
fastest known strongly polynomial-time algorithm 
is $\widetilde{O}(n^2 {\rm EO} + n^3)$~\cite{EmeN26}, where 
$n$ denotes the size of the ground set, 
${\rm EO}$ denotes the time required to 
evaluate the function on a single subset, and 
$\widetilde{O}(\cdot)$ is the Landau symbol
omitting all polylogarithmic factors. 

In this paper, we focus on 
fully combinatorial algorithms
for submodular function minimization~\cite{Iwata02,Iwata03,IwataO09}.
An algorithm is said to be fully combinatorial 
if it needs 
only addition, subtraction and comparison in addition to 
oracle access. 
The time complexity of the 
fastest known fully combinatorial algorithm
for 
submodular function minimization
is $O((n^7 {\rm EO} + n^8)\log n)$~\cite{IwataO09}. 
In this paper, we propose 
a new fully combinatorial algorithm 
for submodular function minimization. 
The time complexity of the proposed algorithm 
is $O(n^5 {\rm EO} + n^6)$.
The proposed algorithm has the following 
feature. 
The existing fully combinatorial algorithms~\cite{Iwata02,Iwata03,IwataO09} 
for submodular function minimization 
maintain a base of the associated base polyhedron 
represented as a convex combination of extreme bases. 
On the other hand, 
the proposed algorithm avoids explicitly 
maintaining such a base 
or its convex decomposition. 

Our algorithm builds on the implication graph framework 
used in \cite{Iwata02}. 
The main difference between the proposed algorithm and the algorithm of \cite{Iwata02}
lies in the procedure for discovering a new implication. 
The algorithm of \cite{Iwata02}
employs an explicit base decomposition, a scaling scheme, and an 
auxiliary flow. On the other hand, our algorithm uses 
a priority-update procedure to discover new implications 
without maintaining a base decomposition. 

\paragraph{AI disclosure.}
The results of this paper were obtained 
by using GPT-6.3 Astra.
The author independently verified 
the mathematical arguments and 
reorganized the proof.
ChatGPT was also used for proofreading.
The author 
takes full responsibility for the 
correctness and content of this paper.

\section{Preliminaries} 

Let $\mathbb{R}$ be the set of real numbers. 
Define 
$[z] \coloneqq \{1,2,\dots,z\}$
for each positive integer $z$.
Furthermore, we define $[0] \coloneqq \emptyset$. 
For each finite set $Z$, each 
vector $x \in \mathbb{R}^Z$, and each subset $X \subseteq Z$,
we define $x(X) \coloneqq \sum_{e \in X}x(e)$.   

We are given a non-empty finite set $V$ of $n$ elements 
and a function 
$\rho \colon 2^V \to \mathbb{R}$ such that 
\begin{equation*}
\forall X,Y \subseteq V \colon 
\rho(X) + \rho(Y) \ge \rho(X \cup Y) + \rho(X \cap Y). 
\end{equation*}
That is, $\rho$ is a \emph{submodular function}. 

We consider the problem of finding 
a subset $X^{\ast} \subseteq V$ such that 
$\rho(X^{\ast}) = \min_{X \subseteq V}\rho(X)$, 
i.e., the problem of finding a minimizer of $\rho$. 
Define ${\rm argmin}(\rho)$ as the set of minimizers 
of $\rho$. 
Define ${\rm EO}$ as the time required 
for a single evaluation of $\rho$.

\section{Algorithm} 
\label{sec:algorithm}

First, we introduce two distinct vertices ${\sf out},{\sf in} \notin V$.
Then we define $U \coloneqq V \cup \{{\sf out},{\sf in}\}$.
In the course of the proposed algorithm, we maintain 
the simple directed graph $D = (U, A)$
satisfying the following conditions. 
\begin{itemize}
\setlength{\parskip}{0mm} 
\setlength{\itemsep}{1.2mm} 
\item
Every vertex in $V$ is reachable  in $D$ from ${\sf out}$. 
\item
The vertex ${\sf in}$ is reachable in $D$ from every vertex in $V$. 
\item 
The vertex ${\sf out}$ is not reachable  in $D$ from ${\sf in}$. 
\end{itemize}
We initialize $D = (U,A)$ by 
\begin{equation*}
A \coloneqq 
\{({\sf out},v) \mid v \in V\}
\cup
\{(v,{\sf in}) \mid v \in V\}. 
\end{equation*} 
Clearly, $D$ defined in this way satisfies the above conditions.

A subset $X \subseteq U$ is said to be \emph{strongly connected} in $D$
if there exists a directed path from $u$ to $v$ in $D$
for every pair of vertices $u,v \in X$. 
(We regard a single vertex as a directed path of length $0$.)
A strongly connected subset $X \subseteq U$ is called 
a \emph{strongly connected component} of $D$ if there does not exist 
a strongly connected subset $Y \subseteq U$
such that $X \subsetneq Y$. 
It is well known that 
the set of strongly connected components of $D$ 
partitions $U$. 
Define $\alpha(D)$ (resp.\ $\beta(D)$) as the strongly connected 
component of $D$ that contains ${\sf out}$ (resp.\ ${\sf in}$). 
Define ${\bf S}^{\ast}_D$ as 
the set of strongly connected components 
of $D$.
Define 
${\bf S}_D \coloneqq {\bf S}^{\ast}_D \setminus \{\alpha(D),\beta(D)\}$
and $k_D \coloneqq |{\bf S}_D|$.
For each subset ${\cal I} \subseteq {\bf S}_D$, we define 
${\cal I}^c \coloneqq {\bf S}_D \setminus {\cal I}$. 

For each pair of elements $X,Y \in {\bf S}^{\ast}_D$, we write 
$X \succeq Y$ if 
some vertex in $Y$ is reachable in $D$ from some vertex in $X$. 
For each pair of elements $X,Y \in {\bf S}^{\ast}_D$, if 
$X \not\succeq Y$ and $Y \not\succeq X$, then 
we write $X \parallel Y$. 
The above assumptions imply that 
$\alpha(D) \succeq X \succeq \beta(D)$ 
for every element $X \in {\bf S}^{\ast}_D$. 
A subset ${\cal I} \subseteq {\bf S}_D$ 
is called an \emph{ideal} on $D$ if 
$Y \in {\cal I}$
for every pair of elements $X,Y \in {\bf S}_D$ such that 
$X \in {\cal I}$ and $X \succeq Y$. 
Define ${\bf I}_D$ as the set of ideals on $D$. 
For each ideal ${\cal I} \in {\bf I}_D$, we define 
\begin{equation*}
\Phi_D({\cal I}) \coloneqq 
(\beta(D) \setminus \{{\sf in}\}) \cup 
\big(\bigcup_{X \in {\cal I}}X\big). 
\end{equation*}
Notice that, 
for every subset $X \subseteq V$, 
there exists an ideal ${\cal I} \in {\bf I}_D$ 
such that $X = \Phi_D({\cal I})$ if and only if, 
for every arc $(u,v) \in A$, 
$u \in X \cup \{{\sf in}\}$ implies that 
$v \in X \cup \{{\sf in}\}$.

Define the function $f \colon {\bf I}_D \to \mathbb{R}$ by 
$f({\cal I}) \coloneqq \rho(\Phi_D({\cal I}))$. 
Then it is not difficult to see that, for every pair of 
ideals ${\cal I},{\cal J} \in {\bf I}_D$, 
${\cal I} \cup {\cal J}, {\cal I} \cap {\cal J} \in {\bf I}_D$
and 
\begin{equation*}
\Phi_D({\cal I} \cup {\cal J}) = \Phi_D({\cal I}) \cup \Phi_D({\cal J}), \ \ 
\Phi_D({\cal I} \cap {\cal J}) = \Phi_D({\cal I}) \cap \Phi_D({\cal J}).
\end{equation*} 
Thus, for every pair of 
ideals ${\cal I},{\cal J} \in {\bf I}_D$,
\begin{equation*}
\begin{split}
f({\cal I}) + f({\cal J}) 
& = 
\rho(\Phi_D({\cal I})) + \rho(\Phi_D({\cal J}))
\ge 
\rho(\Phi_D({\cal I}) \cup \Phi_D({\cal J}))
+ 
\rho(\Phi_D({\cal I}) \cap \Phi_D({\cal J}))\\
& 
=
\rho(\Phi_D({\cal I} \cup {\cal J}))
+ 
\rho(\Phi_D({\cal I} \cap {\cal J}))
=
f({\cal I} \cup {\cal J}) + f({\cal I} \cap {\cal J}). 
\end{split} 
\end{equation*}
That is, $f$ satisfies the submodular inequality. 

For each subset ${\cal S} \subseteq {\bf S}_D$, 
an ordering $(S_1,S_2,\dots,S_{|{\cal S}|})$ of 
elements in ${\cal S}$ 
is called a \emph{linear extension} of ${\cal S}$ if 
$i \le j$ for every pair of integers $i,j \in [|{\cal S}|]$
such that $S_j \succeq S_i$. 
It is not difficult to see that, for every ideal ${\cal S} \in {\bf I}_D$, 
every linear extension $(S_1,S_2,\dots,S_{|{\cal S}|})$ of 
${\cal S}$, and every integer $i \in [|{\cal S}|]$, 
$\{S_1,S_2,\dots, S_i\} \in {\bf I}_D$. 

In our algorithm, we update $D$ in such a way that 
$D$ satisfies 
\begin{equation} \label{eq:minimizer-invariant}
{\rm argmin}(\rho) \subseteq 
\{\Phi_D({\cal I}) \mid {\cal I} \in {\bf I}_D\}. 
\end{equation}
Clearly, the initial directed graph $D$ satisfies this condition. 

\begin{lemma} \label{lem:no-free-components}
If $D$ satisfies \eqref{eq:minimizer-invariant} and 
${\bf S}_D = \emptyset$, then 
${\rm argmin}(\rho) = \{\beta(D) \setminus \{{\sf in}\}\}$. 
\end{lemma} 
\begin{proof}
If ${\bf S}_D = \emptyset$, then 
${\bf I}_D = \{\emptyset\}$.
Thus, 
this lemma immediately follows from \eqref{eq:minimizer-invariant}. 
\end{proof} 

For each element $X \in {\bf S}_D$,
we define 
\begin{equation*}
{\cal C}_X \coloneqq \{Y \in {\bf S}_D \mid X \succeq Y\}.
\end{equation*}
Clearly,  
${\cal C}_X,{\cal C}_X \setminus \{X\} \in {\bf I}_D$
for every element $X \in {\bf S}_D$. 

For each element $X \in {\bf S}_D$, 
we define 
\begin{equation*}
\tau(X) \coloneqq f({\cal C}_X) - f({\cal C}_X \setminus \{X\}).
\end{equation*}
Furthermore, we define 
\begin{equation*}
M \coloneqq \max (\{0\} \cup \{\tau(X) \mid X \in {\bf S}_D\}). 
\end{equation*}

\begin{lemma} \label{lem:marginal-bound} 
Let $X$ be an element in ${\bf S}_D$. 
Then for every ideal ${\cal I} \in {\bf I}_D$ such that 
$X \notin {\cal {I}}$ and ${\cal I} \cup \{X\} \in {\bf I}_D$, 
we have $f({\cal I} \cup \{X\}) - f({\cal I}) \le M$. 
\end{lemma}
\begin{proof}
Let ${\cal I}$ be an ideal in ${\bf I}_D$ such that 
$X \notin {\cal {I}}$ and ${\cal I} \cup \{X\} \in {\bf I}_D$. 
Then ${\cal C}_X \setminus \{X\} \subseteq {\cal I}$.
Thus, 
the submodularity of $f$ implies that 
\begin{equation*}
f({\cal I} \cup \{X\}) - f({\cal I}) 
\le 
f({\cal C}_X) - f({\cal C}_X \setminus \{X\})
= \tau(X) \le M. 
\end{equation*}
This completes the proof. 
\end{proof} 

\begin{lemma} \label{lem:zero-marginal-bound}
If $D$ satisfies \eqref{eq:minimizer-invariant} and 
$M = 0$, then 
$V \setminus \alpha(D) \in {\rm argmin}(\rho)$. 
\end{lemma}
\begin{proof}
First, we prove the following claim. 
\begin{claim} \label{claim:ideal-monotonicity} 
For every pair of ideals ${\cal I}_1,{\cal I}_2 \in {\bf I}_D$ such that 
${\cal I}_2 \subseteq {\cal I}_1$, 
we have $f({\cal I}_1) \le f({\cal I}_2)$.  
\end{claim}
\begin{proof}
If ${\cal I}_1 = \emptyset$, then 
${\cal I}_2 = \emptyset$. 
Thus, in this case, 
$f({\cal I}_1) = f({\cal I}_2)$. 

Assume that ${\cal I}_1 \neq \emptyset$. 
Define 
$\ell_1 \coloneqq |{\cal I}_1|$ and 
$\ell_2 \coloneqq |{\cal I}_2|$.
Let $(S_1,S_2,\dots,S_{\ell_1})$ 
be the ordering 
of ${\cal I}_1$ obtained by appending  
a linear extension of ${\cal I}_1 \setminus {\cal I}_2$
to a linear extension of ${\cal I}_2$. 
Clearly, this is a linear extension of ${\cal I}_1$. 
For every integer $i \in [\ell_1]$, we define 
${\cal S}_i \coloneqq \{S_1,S_2,\dots,S_i\}$. 
Define ${\cal S}_0 \coloneqq \emptyset$. 
For every integer $i \in [\ell_1]$,
since 
${\cal S}_{i-1}, {\cal S}_i \in {\bf I}_D$
and 
$\{S_i\} = {\cal S}_i \setminus {\cal S}_{i-1}$, 
Lemma~\ref{lem:marginal-bound} implies that
$f({\cal S}_i) - f({\cal S}_{i-1}) \le 
M = 0$. 
Since 
${\cal S}_{\ell_1} = {\cal I}_1$ 
and 
${\cal S}_{\ell_2} = {\cal I}_2$,  
this implies that $f({\cal I}_1) \le f({\cal I}_2)$.
\end{proof} 

Let ${\cal I}$ be an ideal in ${\bf I}_D$.
Then Claim~\ref{claim:ideal-monotonicity}
implies that 
$f({\cal I}) \ge f({\bf S}_D)$.  
Thus, \eqref{eq:minimizer-invariant} implies that 
$\Phi_D({\bf S}_D) = V \setminus \alpha(D)$ is a minimizer of 
$\rho$. 
\end{proof} 

\subsection{Subroutine} 
\label{sec:subroutine}

Throughout this subsection, we assume that 
${\bf S}_D \neq \emptyset$ and 
$M > 0$.
Furthermore, we fix $X$ as an element in ${\bf S}_D$ such that $\tau(X) = M$. 
For simplicity, 
we define 
${\cal O}_X \coloneqq ({\cal C}_X)^c$
and $m \coloneqq |{\cal O}_X|$.
In what follows, we prove that we can find 
a new arc that can be added to $D$ while keeping 
\eqref{eq:minimizer-invariant}. 
Notice that, for every ideal ${\cal I} \in {\bf I}_D$,
if $X \in {\cal I}$, then ${\cal C}_X \subseteq {\cal I}$.

\begin{lemma} \label{lem:empty-outside-exclusion}
If $m = 0$, then 
$\Phi_D({\cal I}) \notin {\rm argmin}(\rho)$ for every 
ideal ${\cal I} \in {\bf I}_D$ such that 
$X \in {\cal I}$.
\end{lemma}
\begin{proof}
Let ${\cal I}$ be an ideal in ${\bf I}_D$ such that 
$X \in {\cal I}$. 
Since $m = 0$ (i.e., ${\cal C}_X = {\bf S}_D$), 
${\bf S}_D = {\cal C}_X \subseteq {\cal I} \subseteq {\bf S}_D$. 
Thus, ${\cal C}_X = {\cal I}$. 
Since 
\begin{equation*}
0 < M 
= f({\cal C}_X) - f({\cal C}_X \setminus \{X\})
= f({\cal I}) - f({\cal C}_X \setminus \{X\}),
\end{equation*}
we have $f({\cal I}) > f({\cal C}_X \setminus \{X\})$.
This implies that $\Phi_D({\cal I}) \notin {\rm argmin}(\rho)$. 
\end{proof} 

Define $q_D \coloneqq (k_D)^2$. 
Then we run Algorithm~\ref{alg:find-arc}.
Notice that, throughout this algorithm, we maintain and update 
the linear extension $(Z_1,Z_2,\dots,Z_m)$. 

\begin{algorithm}[ht]
If $m = 0$, then output the arc $(v,{\sf out})$ 
for an arbitrary vertex $v \in X$, and halt.\\
Define the vector 
$h^0 \in \mathbb{R}^{{\cal O}_X}$ by 
$h^0(Y) \coloneqq 0$ for each element $Y \in {\cal O}_X$.\\
Compute a linear extension $(Z_1,Z_2,\dots,Z_m)$ of ${\cal O}_X$.\\
Define $(Z_1^1,Z_2^1,\dots,Z_m^1) \coloneqq (Z_1,Z_2,\dots,Z_m)$.\\
\For{$t = 1,2,\dots,q_D$}
{
  Define ${\cal Z}_0^t \coloneqq {\cal C}_X$. 
  For each integer $i \in [m]$, 
  ${\cal Z}_i^t \coloneqq {\cal Z}_{i-1}^t \cup \{Z_i^t\}$. \\
  Define the vector $d^t \in \mathbb{R}^{{\cal O}_X}$ by 
  $d^t(Z_i^t) \coloneqq f({\cal Z}_i^t) - f({\cal Z}_{i-1}^t)$ 
  for each integer $i \in [m]$.\\
  Define the vector $b^t \in \mathbb{R}^{{\cal O}_X}$ by 
  $b^t(Z_i^t) \coloneqq h^{t-1}(Z_i^t) - d^t(Z_i^t)$ 
  for each integer $i \in [m]$.\\
  Define $g^t \in \mathbb{R}^{{\cal O}_X}$ by $g^t \coloneqq b^t$.\\
  \For{$s = m,m-1,\dots,2$}
  {
    \For{$i = 1,2,\dots,s-1$}
    {
      \If{$g^t(Z_i) < g^t(Z_{i+1})$}
      {
        If $Z_{i+1} \succeq Z_i$, then we exchange the values of 
        $g^t(Z_i)$ and $g^t(Z_{i+1})$.\\
        If $Z_i \parallel Z_{i+1}$, then we exchange $Z_i$ and 
        $Z_{i+1}$ in the linear extension.
      }
    }
  }
  Define the vector $h^t \in \mathbb{R}^{{\cal O}_X}$
  by $h^t \coloneqq g^t$.\\
  Define $(Z_1^{t+1},Z_2^{t+1},\dots,Z_m^{t+1}) \coloneqq (Z_1,Z_2,\dots,Z_m)$.\\
  If $h^t(Z_1^{t+1}) > (k_D - 1)M$, then output the arc $(u,v)$ 
for arbitrary vertices $u \in X$ and $v \in Z_1^{t+1}$, and halt.

}
Output the arc $(v,{\sf out})$ 
for an arbitrary vertex $v \in X$, and halt.
\caption{Finding an arc to add to $D$} 
\label{alg:find-arc}
\end{algorithm}

In Step~13, we do the following operation. 
Let $g^{\circ}$ be $g^t$ immediately before Step~13, and 
let $g^{\bullet}$ be $g^t$ immediately 
after the exchange in Step~13.
Then 
$g^{\bullet}(Z_i) = g^{\circ}(Z_{i+1})$, 
$g^{\bullet}(Z_{i+1}) = g^{\circ}(Z_i)$, 
and 
$g^{\bullet}(Z_j) = g^{\circ}(Z_j)$ for every integer $j \in [m] \setminus \{i,i+1\}$. 
Notice that the linear extension does not change. 
Furthermore, in Step~14, we do the following operation. 
Let $(Z^{\circ}_1,Z^{\circ}_2,\dots,Z^{\circ}_m)$ be 
the linear extension immediately before Step~14, and 
let $(Z^{\bullet}_1,Z^{\bullet}_2,\dots,Z^{\bullet}_m)$ be
that immediately after the exchange in Step~14.
Then 
we have 
$Z_i^{\bullet} = Z_{i+1}^{\circ}$, 
$Z_{i+1}^{\bullet} = Z_i^{\circ}$, 
and 
$Z_j^{\bullet} = Z_j^{\circ}$ 
for every integer $j \in [m] \setminus \{i,i+1\}$. 
Notice that $g^t$ does not change. 
Namely, 
we have 
$g^t(Z_i^{\bullet}) = g^t(Z_{i+1}^{\circ})$, 
$g^t(Z_{i+1}^{\bullet}) = g^t(Z_i^{\circ})$, 
and 
$g^t(Z_j^{\bullet}) = g^t(Z_j^{\circ})$ 
for every integer $j \in [m] \setminus \{i,i+1\}$. 

Let $T$ denote the number of iterations of 
Steps~5--21 of Algorithm~\ref{alg:find-arc}.
Thus, $T \le q_D$. 

\begin{lemma} \label{lem:new-arc}
Let $a$ be the output of Algorithm~\ref{alg:find-arc}. 
Then $a \notin A$.
\end{lemma}
\begin{proof}
First, we assume that 
Algorithm~\ref{alg:find-arc} outputs the arc $a = (v,{\sf out})$ 
at Step~1 or 22. 
If $a \in A$, then $X \subseteq \alpha(D)$.
However, this contradicts the fact that $X \in {\bf S}_D$. 

Next, we assume that 
Algorithm~\ref{alg:find-arc} outputs the arc $a = (u,v)$ 
at Step~20. 
If $a \in A$, then 
we have 
$X \succeq Z_1^{T+1}$. 
However, this contradicts the fact that 
$Z_1^{T+1} \in {\cal O}_X$. 
\end{proof} 

In order to prove that we can find 
a new arc that can be added to $D$ while keeping 
\eqref{eq:minimizer-invariant}, we need the following lemmas. 
For Lemmas~\ref{lem:linear-extension}--\ref{lem:outside-priority-bound}, 
we assume that $m > 0$. 

\begin{lemma} \label{lem:linear-extension} 
In the course of Algorithm~\ref{alg:find-arc}, 
$(Z_1,Z_2,\dots,Z_m)$ is a linear extension of ${\cal O}_X$. 
\end{lemma}
\begin{proof}
The positions of elements in ${\cal O}_X$ in the ordering 
change only in Step~14. 
Furthermore, in Step~14, we exchange the positions of elements in 
${\cal O}_X$
that are adjacent in the ordering and for which 
the relation $\parallel$ holds. 
Thus, if the ordering before the exchange is a linear extension 
of ${\cal O}_X$, then the resulting ordering is a linear extension of 
${\cal O}_X$. This completes the proof. 
\end{proof}

Notice that since ${\cal C}_X$ is an ideal in ${\bf I}_D$, 
Lemma~\ref{lem:linear-extension} implies 
that ${\cal Z}_i^t \in {\bf I}_D$ 
for every integer $t \in [T]$ and every integer $i \in [m]\cup\{0\}$. 
Thus, the function evaluations in Step 7 of Algorithm~\ref{alg:find-arc} 
are well-defined.

\begin{lemma} \label{lem:nonincreasing-priorities}
For every integer $t \in [T+1]$, 
$h^{t-1}(Z_1^t) \ge h^{t-1}(Z_2^t) \ge \dots \ge h^{t-1}(Z_m^t)$. 
\end{lemma}
\begin{proof}
When $t = 1$, this lemma clearly holds. 
Furthermore, 
Steps~10--17 of Algorithm~\ref{alg:find-arc}
perform bubble sort on the values of $g^t$. 
Thus, this lemma holds for every integer $t \in [T+1] \setminus \{1\}$.
\end{proof} 

\begin{lemma} \label{lem:exchange-properties}
Let $t$ be an integer in $[T]$.
In the $t$-th 
iteration of Steps~5--21 of 
Algorithm~\ref{alg:find-arc}, 
we consider some execution of Step~12 
in which $g^t(Z_i) < g^t(Z_{i+1})$.
Let $g^{\circ}$ be $g^t$ immediately before 
Step~13.
Let $g^{\bullet}$ be $g^t$ immediately after 
Step~14.
Let ${\cal I}$ be an ideal in ${\bf I}_D$ such that 
$X \in {\cal I}$.
Then the following statements hold.
\begin{description}
\setlength{\parskip}{0mm} 
\setlength{\itemsep}{1.2mm} 
\item[(A1)]
$g^{\bullet}({\cal I} \setminus {\cal C}_X) \ge 
g^{\circ}({\cal I} \setminus {\cal C}_X)$. 
\item[(A2)]
Assume that there exists a bijection $\eta \colon {\cal I}^c
\to {\cal I}^c$ such that 
$g^{\circ}(Y) \le b^t(\eta(Y))$ for every 
element $Y \in {\cal I}^c$. 
Then 
there exists a bijection $\sigma \colon {\cal I}^c
\to {\cal I}^c$ such that 
$g^{\bullet}(Y) \le b^t(\sigma(Y))$ for every 
element $Y \in {\cal I}^c$. 
\end{description}
\end{lemma}
\begin{proof}
{\bf (A1)} 
If $Z_i \parallel Z_{i+1}$, then 
$g^{\bullet} = g^{\circ}$, which 
implies that 
$g^{\bullet}({\cal I} \setminus {\cal C}_X) = 
g^{\circ}({\cal I} \setminus {\cal C}_X)$. 

Assume that $Z_{i+1} \succeq Z_i$. 
If $Z_{i+1} \in {\cal I} \setminus {\cal C}_X$, 
then since $Z_{i+1} \succeq Z_i$, 
$Z_i \in {\cal I}\setminus {\cal C}_X$. 
Thus, in this case, 
$g^{\bullet}({\cal I} \setminus {\cal C}_X) = 
g^{\circ}({\cal I} \setminus {\cal C}_X)$. 
Next, if $Z_i, Z_{i+1} \in {\cal I}^c$, then 
$g^{\bullet}({\cal I} \setminus {\cal C}_X) = 
g^{\circ}({\cal I} \setminus {\cal C}_X)$. 
Finally, if 
$Z_i \in {\cal I} \setminus {\cal C}_X$
and 
$Z_{i+1} \in {\cal I}^c$, 
then since 
$g^{\circ}(Z_i) < g^{\circ}(Z_{i+1})$, 
$g^{\bullet}({\cal I} \setminus {\cal C}_X) >  
g^{\circ}({\cal I} \setminus {\cal C}_X)$. 

{\bf (A2)} 
If $Z_i \parallel Z_{i+1}$, then 
$g^{\bullet} = g^{\circ}$.
Thus, by defining $\sigma \coloneqq \eta$, 
we obtain a desired bijection. 

Assume that $Z_{i+1} \succeq Z_i$.
If $Z_{i+1} \in {\cal I} \setminus {\cal C}_X$, 
then since 
$Z_i \in {\cal I} \setminus {\cal C}_X$,
a desired bijection can be obtained 
by defining $\sigma \coloneq \eta$. 
If $Z_i, Z_{i+1} \in {\cal I}^c$, then 
a desired bijection can be obtained 
by defining 
$\sigma(Z_i) \coloneqq \eta(Z_{i+1})$,
$\sigma(Z_{i+1}) \coloneqq \eta(Z_i)$,
and 
$\sigma(Z) \coloneqq \eta(Z)$ for 
every element $Z \in {\cal I}^c \setminus \{Z_i,Z_{i+1}\}$. 
If 
$Z_i \in {\cal I} \setminus {\cal C}_X$
and 
$Z_{i+1} \in {\cal I}^c$, then 
since $g^{\circ}(Z_i) < g^{\circ}(Z_{i+1})$
and we exchange the values of 
$g^{\circ}(Z_i)$ and $g^{\circ}(Z_{i+1})$, i.e., 
$g^{\bullet}(Z_{i+1}) = g^{\circ}(Z_i)$, 
a desired bijection can be obtained 
by defining $\sigma \coloneq \eta$. 
\end{proof}
 
\begin{lemma} \label{lem:ideal-marginal-bound} 
Let ${\cal I}$ be an ideal in ${\bf I}_D$ such that 
$X \in {\cal I}$.
Then for every integer $t \in [T]$, 
\begin{equation} \label{eq:ideal-marginal-bound}
d^t({\cal I} \setminus {\cal C}_X) \le 
f({\cal I}) - f({\cal C}_X). 
\end{equation}
Furthermore, if ${\cal I} = {\cal Z}_i^t$ 
for some integer $i \in [m] \cup \{0\}$, 
then \eqref{eq:ideal-marginal-bound} holds with equality. 
\end{lemma}
\begin{proof}
Define $\widehat{\cal Z}^t_i \coloneqq {\cal Z}_i^t \cap {\cal I}$
for each integer $i \in [m] \cup \{0\}$. 
Then for every integer $i \in [m]$
such that $Z_i^t \notin {\cal I}$,  
$\widehat{\cal Z}^t_i = \widehat{\cal Z}^t_{i-1}$ and 
$f(\widehat{\cal Z}^t_i) - f(\widehat{\cal Z}^t_{i-1}) = 0$. 
On the other hand, for every integer $i \in [m]$
such that $Z_i^t \in {\cal I}$, 
$\widehat{\cal Z}^t_i = \widehat{\cal Z}^t_{i-1} \cup \{Z_i^t\}$ 
and the submodularity of $f$ implies that 
\begin{equation*}
f(\widehat{\cal Z}^t_i) - f(\widehat{\cal Z}^t_{i-1}) 
\ge 
f({\cal Z}_i^t) - f({\cal Z}_{i-1}^t) 
= 
d^t(Z_i^t).
\end{equation*}
Thus, since ${\cal I} = \widehat{\cal Z}_m^t$ and 
${\cal C}_X = \widehat{\cal Z}_0^t$, we have 
\begin{equation*}
\begin{split}
f({\cal I}) - f({\cal C}_X)
& = 
\sum_{i \in [m]}
(f(\widehat{\cal Z}^t_i) - f(\widehat{\cal Z}^t_{i-1}))
\ge 
\sum_{i \in [m] \colon Z_i^t \in {\cal I}}
(f({\cal Z}^t_i) - f({\cal Z}^t_{i-1}))\\
& 
= 
\sum_{i \in [m] \colon Z_i^t \in {\cal I}}
d^t(Z_i^t)
= 
d^t({\cal I} \setminus {\cal C}_X). 
\end{split}
\end{equation*}
This completes the proof of the first part of this lemma. 

If ${\cal I} = {\cal Z}_0^t = {\cal C}_X$, then 
$d^t({\cal I}\setminus {\cal C}_X) = 0 = f({\cal I}) - f({\cal C}_X)$. 
Assume that ${\cal I} = {\cal Z}_{\ell}^t$ for some integer $\ell \in [m]$. 
Then for every integer $i \in [\ell]$, 
\begin{equation*}
f(\widehat{\cal Z}^t_i) - f(\widehat{\cal Z}^t_{i-1}) 
=  
f({\cal Z}^t_i) - f({\cal Z}^t_{i-1}) 
= 
d^t(Z_i^t).
\end{equation*}
Thus, since ${\cal I} = {\cal Z}_{\ell}^t$ and 
${\cal C}_X = {\cal Z}^t_0$, we have 
\begin{equation*}
f({\cal I}) - f({\cal C}_X)
= 
\sum_{i \in [\ell]}
(f({\cal Z}^t_i) - f({\cal Z}^t_{i-1}))\\
=  
\sum_{i \in [\ell]}
d^t(Z_i^t)
= 
d^t({\cal I} \setminus {\cal C}_X). 
\end{equation*}
This completes the proof of the second part of this lemma. 
\end{proof} 

\begin{lemma} \label{lem:inside-priority-growth}
Let ${\cal I}$ be an ideal in ${\bf I}_D$ such that 
$X \in {\cal I}$ and 
$\Phi_D({\cal I}) \in {\rm argmin}(\rho)$. 
Then for 
every integer $t \in [T]$, 
we have 
$h^t({\cal I} \setminus {\cal C}_X) \ge t M$. 
\end{lemma}
\begin{proof}
Since $\Phi_D({\cal I}) \in {\rm argmin}(\rho)$ and 
${\cal C}_X \setminus \{X\} \in {\bf I}_D$, we have
$f({\cal I}) \le f({\cal C}_X \setminus \{X\})$.
Thus, since $\tau(X) = M$,
Lemma~\ref{lem:ideal-marginal-bound} implies that 
\begin{equation*} 
d^t({\cal I} \setminus {\cal C}_X) 
\le 
f({\cal I}) - f({\cal C}_X)
\le 
f({\cal C}_X \setminus \{X\}) - f({\cal C}_X)
= - M.
\end{equation*}
By applying (A1) of Lemma~\ref{lem:exchange-properties} 
to the exchanges in Steps~13 and 14 of the $t$-th iteration, 
we have $h^t({\cal I} \setminus {\cal C}_X)
\ge 
b^t({\cal I} \setminus {\cal C}_X)$.
Thus,  
\begin{equation*}
h^t({\cal I} \setminus {\cal C}_X)
\ge 
b^t({\cal I} \setminus {\cal C}_X)
=
h^{t-1}({\cal I} \setminus {\cal C}_X) - d^t({\cal I} \setminus {\cal C}_X)
\ge 
h^{t-1}({\cal I} \setminus {\cal C}_X) + M. 
\end{equation*}
Thus, $h^t({\cal I} \setminus {\cal C}_X) \ge h^0({\cal I} \setminus {\cal C}_X)
+ tM = tM$. 
This completes the proof. 
\end{proof} 

For each subset ${\cal A} \subseteq {\cal O}_X$
and each non-negative integer $i$, 
we define $P_{{\cal A}}(i) \coloneqq i (|{\cal A}| - i) M$.
For each subset ${\cal A} \subseteq {\cal O}_X$
and each vector $z \in \mathbb{R}^{{\cal O}_X}$, 
we define the function $\Delta_{{\cal A},z} \colon 2^{\cal A} \to \mathbb{R}$ by 
\begin{equation*}
\Delta_{{\cal A},z}({\cal Y}) \coloneqq z({\cal Y}) 
- P_{{\cal A}}(|{\cal Y}|). 
\end{equation*}
For each subset ${\cal A} \subseteq {\cal O}_X$, 
we define the function 
$\Psi_{\cal A} \colon \mathbb{R}^{{\cal O}_X} \to \mathbb{R}$
by 
\begin{equation*}
\Psi_{\cal A}(z) 
\coloneqq \max_{{\cal Y} \subseteq {\cal A}}\Delta_{{\cal A},z}({\cal Y})
\ge \Delta_{{\cal A},z}(\emptyset) = 0.
\end{equation*}

\begin{lemma} \label{lem:outside-prefix-nonnegativity}
Let ${\cal I}$ be an ideal in ${\bf I}_D$ such that 
$X \in {\cal I}$ and 
$\Phi_D({\cal I}) \in {\rm argmin}(\rho)$, 
and let $t$ be an integer in $[T]$.
Assume that 
${\cal I}^c = \{Z_{j_1}^t,Z_{j_2}^t,\dots,Z_{j_r}^t\}$ 
and $j_1 < j_2 < \cdots < j_r$, where 
we define $r \coloneqq |{\cal I}^c|$. 
Then 
$d^t(\{Z_{j_1}^t,Z_{j_2}^t,\dots,Z_{j_{\ell}}^t\}) \ge 0$ for every 
integer $\ell \in [r]$. 
\end{lemma}
\begin{proof}
Define ${\cal B}_{\ell} \coloneqq \{Z_{j_1}^t,Z_{j_2}^t,\dots,Z_{j_{\ell}}^t\}$
for each integer $\ell \in [r]$.
Then for every integer $\ell \in [r]$, 
${\cal B}_{\ell} = {\cal Z}^t_{j_{\ell}} \setminus {\cal I}$. 
For each integer $i \in [m] \cup \{0\}$, 
we define ${\cal J}_i \coloneqq {\cal I} \cup {\cal Z}^t_i$, which 
is an ideal in ${\bf I}_D$. 

For each integer $i \in [m]$, 
if $Z_i^t \in {\cal I}$, then 
${\cal J}_i = {\cal J}_{i-1}$.
For each integer $i \in [m]$, 
if $Z_i^t \in {\cal I}^c$, then  
${\cal J}_i = {\cal J}_{i-1} \cup \{Z_i^t\}$, 
i.e., 
$\{Z_i^t\} = {\cal Z}_i^t \setminus {\cal Z}_{i-1}^t 
= {\cal J}_i \setminus {\cal J}_{i-1}$.
Thus, for each integer $i \in [m]$ such that 
$Z_i^t \in {\cal I}^c$, 
since ${\cal Z}_{i-1}^t \subseteq {\cal J}_{i-1}$,
the submodularity of $f$ implies that 
\begin{equation*}
d^t(Z_i^t) 
= 
f({\cal Z}^t_i) - f({\cal Z}^t_{i-1}) 
\ge  
f({\cal J}_i) - f({\cal J}_{i-1}).
\end{equation*}
Thus, for every integer $\ell \in [r]$, 
since ${\cal J}_0 = {\cal I}$, we have
\begin{equation*}
d^t({\cal B}_{\ell}) 
= \sum_{i \in [j_{\ell}] \colon Z_i^t \in {\cal I}^c}d^t(Z_i^t)
\ge \sum_{i \in [j_{\ell}]}(f({\cal J}_i) - f({\cal J}_{i-1}))
= f({\cal I} \cup {\cal Z}^t_{j_{\ell}}) - f({\cal I})
\ge 0, 
\end{equation*}
where 
the second inequality follows from the fact that 
$\Phi_D({\cal I}) \in {\rm argmin}(\rho)$. 
\end{proof}

\begin{lemma} \label{lem:potential-monotonicity}
Let ${\cal I}$ be an ideal in ${\bf I}_D$ such that 
$X \in {\cal I}$ and 
$\Phi_D({\cal I}) \in {\rm argmin}(\rho)$, 
and 
let $t$ be an integer in $[T]$. 
Then 
\begin{equation*}
\Psi_{{\cal I}^c}(h^t)
\le 
\Psi_{{\cal I}^c}(b^t) 
\le
\Psi_{{\cal I}^c}(h^{t-1}).
\end{equation*}
\end{lemma}
\begin{proof}
Assume that 
${\cal I}^c = \{Z_{j_1}^t,Z_{j_2}^t,\dots,Z_{j_r}^t\}$ 
and $j_1 < j_2 < \cdots < j_r$, where 
we define $r \coloneqq |{\cal I}^c|$. 
For each integer $\ell \in [r]$, 
we define 
${\cal B}_{\ell} \coloneqq \{Z_{j_1}^t,Z_{j_2}^t,\dots,Z_{j_{\ell}}^t\}$. 
Define ${\cal B}_0 \coloneqq \emptyset$. 

First, we prove that 
$\Psi_{{\cal I}^c}(b^t) \le 
\Psi_{{\cal I}^c}(h^{t-1})$. 
Let ${\cal Y}$ be a subset of ${\cal I}^c$.
Then in what follows, we prove that 
$\Delta_{{\cal I}^c,b^t}({\cal Y}) \le \Psi_{{\cal I}^c}(h^{t-1})$, which 
implies that 
$\Psi_{{\cal I}^c}(b^t) \le 
\Psi_{{\cal I}^c}(h^{t-1})$. 
If ${\cal Y} = \emptyset$, then 
$\Delta_{{\cal I}^c,b^t}({\cal Y}) = 0 \le \Psi_{{\cal I}^c}(h^{t-1})$.
Thus, from here, we assume that ${\cal Y} \neq \emptyset$. 
Define $y \coloneqq |{\cal Y}|$. 
Let $\xi$ be the maximum 
integer in $[r]$ such that 
$Z_{j_{\xi}}^t \in {\cal Y}$. 
Then ${\cal Y} \subseteq {\cal B}_{\xi}$.
Furthermore, for every integer $\ell \in [r]$, 
Lemma~\ref{lem:marginal-bound}
implies that 
\begin{equation*}
d^t(Z_{j_{\ell}}^t) 
=
f({\cal Z}^t_{j_{\ell}}) - f({\cal Z}^t_{j_{\ell}-1})
\le M.
\end{equation*}
Thus, Lemma~\ref{lem:outside-prefix-nonnegativity}
implies that 
\begin{equation*}
d^t({\cal Y}) 
= d^t({\cal B}_{\xi}) - d^t({\cal B}_{\xi} \setminus {\cal Y}) 
\ge - d^t({\cal B}_{\xi} \setminus {\cal Y})
\ge - (\xi - y) M.
\end{equation*}
Thus, 
\begin{equation} \label{eq:updated-priority-bound}
b^t({\cal Y}) 
= 
h^{t-1}({\cal Y}) - d^t({\cal Y})
\le 
h^{t-1}({\cal Y}) + (\xi - y)M.
\end{equation}
Lemma~\ref{lem:nonincreasing-priorities} implies that 
\begin{equation*}
\begin{split}
h^{t-1}({\cal Y}) & \le h^{t-1}({\cal B}_{y-1}) + h^{t-1}(Z_{j_{\xi}}^t) \\
h^{t-1}({\cal Y}) & \le h^{t-1}({\cal B}_{\xi}) - (\xi - y) h^{t-1}(Z_{j_{\xi}}^t).
\end{split}
\end{equation*} 
By multiplying the first inequality by $\xi - y$ and adding it to 
the second inequality, we obtain 
\begin{equation} \label{eq:weighted-prefix-bound}
h^{t-1}({\cal Y}) 
\le 
\frac{(\xi - y) \cdot h^{t-1}({\cal B}_{y-1})
+ h^{t-1}({\cal B}_{\xi})}{\xi - y + 1}.
\end{equation}
Furthermore,  
\begin{equation*}
\frac{(\xi - y) \cdot P_{{\cal I}^c}(y-1)
+ P_{{\cal I}^c}(\xi)}{\xi - y + 1} = 
P_{{\cal I}^c}(y) - (\xi - y)M. 
\end{equation*}
Thus, \eqref{eq:updated-priority-bound} and 
\eqref{eq:weighted-prefix-bound} imply that 
\begin{equation*}
\begin{split}
\Delta_{{\cal I}^c,b^t}({\cal Y})
& = b^t({\cal Y}) - P_{{\cal I}^c}(y)
\le h^{t-1}({\cal Y}) + (\xi - y)M - P_{{\cal I}^c}(y) \\
& \le \frac{(\xi - y) \cdot h^{t-1}({\cal B}_{y-1})
+ h^{t-1}({\cal B}_{\xi})}{\xi - y + 1}
 - \frac{(\xi - y) \cdot P_{{\cal I}^c}(y-1)
+ P_{{\cal I}^c}(\xi)}{\xi - y + 1} \\
& = \frac{(\xi - y) \cdot \Delta_{{\cal I}^c,h^{t-1}}({\cal B}_{y-1})
+ \Delta_{{\cal I}^c,h^{t-1}}({\cal B}_{\xi})
}{\xi - y + 1}\\
& \le \frac{(\xi - y) \cdot \Psi_{{\cal I}^c}(h^{t-1}) 
+ \Psi_{{\cal I}^c}(h^{t-1})}{\xi - y + 1}
= \Psi_{{\cal I}^c}(h^{t-1}).
\end{split}
\end{equation*}
This implies that 
$\Psi_{{\cal I}^c}(b^t)
\le 
\Psi_{{\cal I}^c}(h^{t-1})$.

Next, we prove that 
$\Psi_{{\cal I}^c}(b^t) 
\ge \Psi_{{\cal I}^c}(h^t)$. 
Since we define $g^t \coloneq b^t$ in Step 9
of Algorithm~\ref{alg:find-arc}, 
it follows from 
Lemma~\ref{lem:exchange-properties}
that 
there exists a bijection $\sigma \colon {\cal I}^c
\to {\cal I}^c$ such that 
$h^t(Y) \le b^t(\sigma(Y))$ for every 
element $Y \in {\cal I}^c$. 
For each subset ${\cal Y} \subseteq {\cal I}^c$, 
we define 
$\sigma({\cal Y}) \coloneqq \{\sigma(Y) \mid Y \in {\cal Y}\} \subseteq {\cal I}^c$. 
Thus, for every subset ${\cal Y} \subseteq {\cal I}^c$, 
\begin{equation*}
h^t({\cal Y}) \le 
b^t(\sigma({\cal Y})), \ \ \ 
P_{{\cal I}^c}(|{\cal Y}|) = P_{{\cal I}^c}(|\sigma({\cal Y})|). 
\end{equation*}
Thus, for every subset ${\cal Y} \subseteq {\cal I}^c$, 
$\Delta_{{\cal I}^c,h^t}({\cal Y}) \le 
\Delta_{{\cal I}^c,b^t}(\sigma({\cal Y}))$. 
This implies that 
$\Psi_{{\cal I}^c}(h^t) \le 
\Psi_{{\cal I}^c}(b^t)$.
This completes the proof.  
\end{proof}

\begin{lemma} \label{lem:outside-priority-bound} 
Let ${\cal I}$ be an ideal in ${\bf I}_D$ such that 
$X \in {\cal I}$ and 
$\Phi_D({\cal I}) \in {\rm argmin}(\rho)$. 
Then for every integer $t \in [T]$, 
for every element $Y \in {\cal I}^c$, 
we have $h^t(Y) \le (k_D - 1)M$. 
\end{lemma}
\begin{proof}
Lemma~\ref{lem:potential-monotonicity}
implies that 
$\Psi_{{\cal I}^c}(h^t) \le \Psi_{{\cal I}^c}(h^0) = 0$.
Thus, for every element $Y \in {\cal I}^c$, since 
\begin{equation*}
h^t(Y) - (|{\cal I}^c|-1)M = \Delta_{{\cal I}^c,h^t}(\{Y\}) 
\le \Psi_{{\cal I}^c}(h^t) \le 0, 
\end{equation*}
we have 
$h^t(Y) \le (|{\cal I}^c|-1)M \le (k_D -1)M$.
This completes the proof. 
\end{proof} 

\begin{lemma} \label{lem:invariant-preservation}
Let $a$ be the output of Algorithm~\ref{alg:find-arc}. 
Define the directed graph $D^{\prime}$ as 
$(U,A \cup \{a\})$.  
Assume that $D$ satisfies \eqref{eq:minimizer-invariant}.
Then 
$D^{\prime}$ satisfies \eqref{eq:minimizer-invariant}. 
\end{lemma}
\begin{proof}
First, we confirm that 
$D^{\prime}$ satisfies the three conditions stated at the beginning 
of Section~\ref{sec:algorithm}. Clearly, 
the first two conditions are preserved by adding an arc. 
Since $X \in {\bf S}_D$, no vertex in $X$ is reachable in $D$ from ${\sf in}$. 
Thus, since the tail of $a$ belongs to $X$, the third condition is also preserved.

Assume that $m = 0$.
Then $a = (v,{\sf out})$ for some vertex $v \in X$.
In this case, Lemma~\ref{lem:empty-outside-exclusion} and \eqref{eq:minimizer-invariant}
imply that 
\begin{equation} \label{eq:exclude-component}
{\rm argmin}(\rho) 
\subseteq 
\{\Phi_D({\cal I}) \mid {\cal I} \in {\bf I}_D, X \notin {\cal I}\}
= 
\{\Phi_{D^{\prime}}({\cal I}) \mid {\cal I} \in {\bf I}_{D^{\prime}}\}.
\end{equation} 

Now we assume that $m > 0$. 

First, we consider the case where 
Algorithm~\ref{alg:find-arc} halts at Step~20. 
In other words, we assume that 
$h^T(Z_1^{T+1}) > (k_D - 1)M$. 
Let ${\cal I}$ be an ideal in ${\bf I}_D$ such that 
$X \in {\cal I}$ and $\Phi_D({\cal I}) \in {\rm argmin}(\rho)$. 
If $Z_1^{T+1} \in {\cal I}^c$, 
then Lemma~\ref{lem:outside-priority-bound} implies that 
$h^T(Z_1^{T+1}) \le (k_D - 1)M$.
However, this contradicts the above assumption. 
Thus, $Z_1^{T+1} \in {\cal I}$. 
This implies that 
\begin{equation*}
\begin{split}
{\rm argmin}(\rho) 
& \subseteq 
\{\Phi_D({\cal I}) \mid {\cal I} \in {\bf I}_D, X \notin {\cal I}\}
\cup
\{\Phi_D({\cal I}) \mid {\cal I} \in {\bf I}_D, X \in {\cal I}, Z_1^{T+1} \in {\cal I}\}\\
& = 
\{\Phi_{D^{\prime}}({\cal I}) \mid {\cal I} \in {\bf I}_{D^{\prime}}\}.
\end{split}
\end{equation*} 
This implies that $D^{\prime}$ satisfies \eqref{eq:minimizer-invariant}.

Next, we consider the case where 
Algorithm~\ref{alg:find-arc} halts at Step~22. 
Let ${\cal I}$ be an ideal in ${\bf I}_D$ such that 
$X \in {\cal I}$.
If $\Phi_D({\cal I}) \in {\rm argmin}(\rho)$, 
then  
\begin{equation*}
q_D M
\le
h^{q_D}({\cal I} \setminus {\cal C}_X) 
\le 
|{\cal I} \setminus {\cal C}_X|(k_D-1)M
\le 
(k_D-1)^2M.
\end{equation*}
The first inequality follows from Lemma~\ref{lem:inside-priority-growth}.
Furthermore, the second inequality follows from 
Lemma~\ref{lem:nonincreasing-priorities} with $t = q_D + 1$ since 
the condition in Step~20 of Algorithm~\ref{alg:find-arc}
is not satisfied in the $q_D$-th iteration.
Since $M > 0$ and $q_D = (k_D)^2 > (k_D-1)^2$, 
this is a contradiction. 
Thus, 
$\Phi_D({\cal I}) \notin {\rm argmin}(\rho)$. 
This implies that \eqref{eq:exclude-component} holds
and $D^{\prime}$ satisfies \eqref{eq:minimizer-invariant}.
\end{proof} 

We evaluate the time complexity of Algorithm~\ref{alg:find-arc}. 
Notice that $k_D,m \le n$.  
As preprocessing, 
we first compute the reachability relation on
$U$ by running a depth-first search from each vertex in $U$.
This preprocessing takes $O(n^3)$ time.
After this preprocessing, for every pair of elements $X,Y \in {\bf S}_D$, 
we can determine whether $X \succeq Y$ in $O(1)$ time. 
In Step~7 of each iteration, 
$d^t$ can be constructed in $O(n{\rm EO} + n^2)$ time.
For a fixed integer $t \in [T]$, 
Steps~10--17 take $O(n^2)$ time.
Since $D$ is fixed in Algorithm~\ref{alg:find-arc}, 
we compute 
$(k_D- 1)M$ for Step~20 of Algorithm~\ref{alg:find-arc} 
once per call by using $O(n)$ additions.
This implies that Algorithm~\ref{alg:find-arc} is fully combinatorial.
In addition, since $T \le q_D \le n^2$, 
the total time complexity of 
Algorithm~\ref{alg:find-arc} is $O(n^3{\rm EO} + n^4)$. 

\subsection{Proposed algorithm} 

We are now ready to explain the whole 
algorithm (see Algorithm~\ref{alg:main}). 
It should be noted that, at the beginning of each iteration of Algorithm 2,
we need to compute the strongly connected components of $D$, 
the relation $\succeq$, and the value $\tau(X)$ for each 
element $X \in {\bf S}_D$.
These updates take $O(n{\rm EO} + n^3)$ time.
Furthermore, since Algorithm~\ref{alg:find-arc} is fully combinatorial, 
Algorithm~\ref{alg:main} is fully combinatorial.

\begin{algorithm}[ht]
Initialize $D = (U,A)$ by 
$A \coloneqq \{({\sf out},v) \mid v \in V\}
\cup  \{(v,{\sf in}) \mid v \in V\}$.\\
\uIf{${\bf S}_D = \emptyset$}
{
  Output $\beta(D) \setminus \{{\sf in}\}$, and halt.
}
\uElseIf{$M = 0$}
{
  Output $V \setminus \alpha(D)$, and halt. 
}
\Else
{
  Find an element $X \in {\bf S}_D$ such that $\tau(X) = M$.\\ 
  Update $A \coloneqq A \cup \{a\}$, where $a$ is the output of Algorithm~\ref{alg:find-arc} for $X$.\\
  Go back to Step~2.
}
\caption{Fully combinatorial algorithm for submodular function minimization}
\label{alg:main}
\end{algorithm}

Lemma~\ref{lem:new-arc} implies that 
Algorithm~\ref{alg:main} halts after $O(n^2)$ iterations.

\begin{theorem} \label{thm:correctness}
Algorithm~\ref{alg:main} correctly finds 
a minimizer of $\rho$. 
\end{theorem}
\begin{proof}
Lemma~\ref{lem:invariant-preservation} implies that
$D$ satisfies \eqref{eq:minimizer-invariant}
in the course of Algorithm~\ref{alg:main}.
Thus, this theorem follows from 
Lemmas~\ref{lem:no-free-components} and 
\ref{lem:zero-marginal-bound}. 
\end{proof} 

As proved in Section~\ref{sec:subroutine}, 
the time complexity of 
Algorithm~\ref{alg:find-arc} is $O(n^3 {\rm EO} + n^4)$. 
Thus, since the number of iterations of Algorithm~\ref{alg:main}
is $O(n^2)$, the total time complexity of 
Algorithm~\ref{alg:main} is $O(n^5{\rm EO} + n^6)$. 

\section{Representing all Minimizers}

Let $D$ be the directed graph at termination of Algorithm~\ref{alg:main}.
By \eqref{eq:minimizer-invariant}, every minimizer of $\rho$ can 
be represented by some ideal in ${\bf I}_D$. 
We show how to add arcs to $D$ so that 
the set of ideals in the resulting graph represents exactly the 
minimizers of $\rho$. 

Notice that when ${\bf S}_D = \emptyset$, 
Lemma~\ref{lem:no-free-components} implies that 
$\beta(D) \setminus \{{\sf in}\}$ is the unique minimizer of $\rho$. 
Thus, it is sufficient to consider the case where $M = 0$. 
In what follows, we assume that $M = 0$. 

Let $X$ be an element in ${\bf S}_D$. 
Define 
\begin{equation*}
{\cal P}_X \coloneqq \{Y \in {\bf S}_D \mid Y \succeq X\}.
\end{equation*}
Since $({\cal P}_X)^c$ is largest 
among all the 
ideals ${\cal I} \in {\bf I}_D$ 
such that $X \notin {\cal I}$, 
Claim~\ref{claim:ideal-monotonicity} implies that 
\begin{equation*}
f(({\cal P}_X)^c) = \min_{{\cal I} \in {\bf I}_D \colon X \notin {\cal I}}
f({\cal I}). 
\end{equation*}
By using this equality, we can determine whether there exists an ideal 
${\cal I} \in {\bf I}_D$ such that 
$X \notin {\cal I}$ and $\Phi_D({\cal I}) \in {\rm argmin}(\rho)$. 
If $f(({\cal P}_X)^c) > f({\bf S}_D)$, then 
there does not exist an 
ideal ${\cal I} \in {\bf I}_D$ such that 
$X \notin {\cal I}$ and 
$\Phi_D({\cal I}) \in {\rm argmin}(\rho)$. 
This implies that $X \in {\cal I}$ 
for every ideal ${\cal I} \in {\bf I}_D$ such that 
$\Phi_D({\cal I}) \in {\rm argmin}(\rho)$. 
On the other hand, 
if $f(({\cal P}_X)^c) = f({\bf S}_D)$, then 
there exists 
an ideal ${\cal I} \in {\bf I}_D$ such that 
$X \notin {\cal I}$ and 
$\Phi_D({\cal I}) \in {\rm argmin}(\rho)$. 
Define 
\begin{equation*}
{\cal K} \coloneq \{X \in {\bf S}_D \mid f(({\cal P}_X)^c) > f({\bf S}_D)\}. 
\end{equation*}
Then ${\cal K}$ is the intersection of all the ideals 
${\cal I} \in {\bf I}_D$ such that 
$\Phi_D({\cal I}) \in {\rm argmin}(\rho)$. 
Notice that ${\cal K}$ is an ideal in ${\bf I}_D$, 
and the submodularity of $\rho$ implies that 
$\Phi_D({\cal K}) \in {\rm argmin}(\rho)$. 
This implies that 
$\Phi_{D}({\cal K})$ is the unique minimal minimizer of $\rho$. 

Let ${\cal I}$ be an ideal in ${\bf I}_D$ 
such that ${\cal K} \subseteq {\cal I}$. 
Then 
Claim~\ref{claim:ideal-monotonicity} implies that 
\begin{equation*}
f({\bf S}_D) = f({\cal K}) \ge f({\cal I}) \ge f({\bf S}_D). 
\end{equation*}
This implies that 
\begin{equation*}
{\rm argmin}(\rho) = \{\Phi_D({\cal I}) \mid {\cal K} \subseteq 
{\cal I} \in {\bf I}_D\}.
\end{equation*}
For each element $X \in {\cal K}$, we select a vertex $v_X \in X$.
Then we define $D^{\prime}$ as the directed graph obtained 
from $D$ by adding the arcs $({\sf in},v_X)$ to $D$ 
for all the elements $X \in {\cal K}$.
Then 
\begin{equation*}
{\rm argmin}(\rho) = 
\{\Phi_D({\cal I}) \mid {\cal K} \subseteq 
{\cal I} \in {\bf I}_D\}
= 
\{\Phi_{D^{\prime}}({\cal I}) \mid {\cal I} \in {\bf I}_{D^{\prime}}\}.
\end{equation*}
That is, $D^{\prime}$ represents all the minimizers of $\rho$.
We can construct $D^{\prime}$ 
in $O(n^5{\rm EO} + n^6)$ time.

\bibliographystyle{plain}
\bibliography{combinatorial_sfm_bib}

@article{Iwata03,
  author       = {Satoru Iwata},
  title        = {A Faster Scaling Algorithm for Minimizing Submodular Functions},
  journal      = {{SIAM} Journal on Computing},
  volume       = {32},
  number       = {4},
  pages        = {833--840},
  year         = {2003},
  doi          = {10.1137/S0097539701397813},
}

@article{Iwata02,
  author       = {Satoru Iwata},
  title        = {A Fully Combinatorial Algorithm for Submodular Function Minimization},
  journal      = {Journal of Combinatorial Theory, Series B},
  volume       = {84},
  number       = {2},
  pages        = {203--212},
  year         = {2002},
  doi          = {10.1006/JCTB.2001.2072},
}

@techreport{EmeN26,
  title = {A Faster Strongly Polynomial Time Algorithm for Submodular Function Minimization},
  author = {Alina Ene and Huy L. Nguyen},
  year = {2026},
  number = {arXiv:2610.25403},
  institution = {arXiv},
}

@book{GrotschelLS93,
  author       = {Martin Gr{\"{o}}tschel and
                  L{\'{a}}szl{\'{o}} Lov{\'{a}}sz and
                  Alexander Schrijver},
  title        = {Geometric Algorithms and Combinatorial Optimization},
  series       = {Algorithms and Combinatorics},
  volume       = {2},
  publisher    = {Springer},
  year         = {1993},
  doi          = {10.1007/978-3-642-7},
  edition = {2nd Corrected},
  address = {Berlin, Heidelberg, Germany}, 
}

@article{IwataFF01,
  author    = {Satoru Iwata and
               Lisa Fleischer and
               Satoru Fujishige},
  title     = {A combinatorial strongly polynomial algorithm for minimizing
               submodular functions},
  journal   = {Journal of the {ACM}},
  volume    = {48},
  number    = {4},
  year      = {2001},
  pages     = {761--777},
  doi       = {10.1145/502090.502096}, 
}

@article{Schrijver00,
  author    = {Alexander Schrijver},
  title     = {A Combinatorial Algorithm Minimizing Submodular Functions
               in Strongly Polynomial Time},
  journal   = {Journal of Combinatorial Theory, Series B},
  volume    = {80},
  number    = {2},
  year      = {2000},
  pages     = {346--355},
  doi       = {10.1006/jctb.2000.1989}, 
}

@inproceedings{IwataO09,
  author       = {Satoru Iwata and
                  James B. Orlin},
  editor       = {Claire Mathieu},
  title        = {A simple combinatorial algorithm for submodular function minimization},
  booktitle    = {Proceedings of the Twentieth Annual {ACM-SIAM} Symposium on Discrete Algorithms}, 
  pages        = {1230--1237},
  publisher    = {Society for Industrial and Applied Mathematics},
  year         = {2009},
  doi          = {10.1137/1.9781611973068.133},
  address      = {Philadelphia, PA},
}

\end{document}